# Towards an atomistic foundation model for atmospheric aerosol nucleation

Yongjian Lian[1], Xurong Bai[1], Xiaojing Shen[2], Ruoying Yuan[1], Wenli Xu[1], Yiyang Jiao[1], Yaqing Chen[1], Shuang Zhang[1], Hongjun Mao[1], Jianfei Peng[1]*, Shuai Jiang[1]*

[1]College of Environmental Science and Engineering, Nankai University & Tianjin Key Laboratory of Urban Transport Emission Research & State Environmental Protection Key Laboratory of Urban Ambient Air Particulate Matter Pollution Prevention and Control, Tianjin, 300071, China

[2]State Key Laboratory of Severe Weather & Key Laboratory of Atmospheric Chemistry of CMA, Chinese Academy of Meteorological Sciences, Beijing, 100081, China

Corresponding Author: pengjianfei@nankai.edu.cn, shuaijiang@nankai.edu.cn

# Abstract:

Atmospheric new particle formation involves molecular clusters with diverse chemical compositions, sizes and configurations, posing substantial challenges for quantum-chemical simulations. Machine-learning interatomic potentials (MLIPs) offer an efficient alternative, but their transferability to unseen cluster sizes, compositions and chemical systems remains challenging. Using a quantum-chemical sulfuric acid-base cluster database, we systematically investigate to what extent pretraining–fine-tuning improves transferability and develop an atomistic foundation model across cluster systems. With sufficient data, fine-tuning reduces binding-energy errors by a median of 33-78% and force errors by 31-82% relative to training from-scratch. Below a threshold—at 25% of the fine-tuning data—the direction reverses: pretraining degrades performance, identifying a data-efficiency boundary for transfer. Our best-performing model achieves mean absolute errors below 1 kcal/mol for energy and 1 kcal/mol/Å for forces in unseen cluster sizes up to 20 acid-base pairs, quaternary and quinary clusters, and selected alkylamine- and alkanolamine-containing systems excluded from training. We further apply the model to identify particle-like structural organization during the formation and growth of an unseen system. The model not only provides accurate descriptions of the energy changes, but also captures the emergence of solvation shell and reconstruction of the hydrogen bond network, showing that transfer preserves physically meaningful structural organization. These results frame transferability as a conditional, data-dependent property and provide a systematic route to deciding when pretrained MLIPs can be trusted for atmospheric cluster formation and growth.

# 1. Introduction

Atmospheric new particle formation (NPF) is the dominant source of aerosol particle number and an important contributor to cloud condensation nuclei (CCN) population, with substantial implications for cloud radiative properties and climate[1-5]. Over the past decade, substantial progress has been made in elucidating the molecular mechanisms underlying NPF, particularly through field observations and controlled experiments in the CERN CLOUD chamber. Early studies established the importance of sulfuric acid–ammonia (SA-AM) nucleation, while subsequent investigations demonstrated that trace amines, particularly dimethylamine, can dramatically enhance particle formation through acid-base stabilization[6, 7]. Further advances have revealed the important roles of highly oxygenated organic molecules, iodine oxoacids and synergistic interactions among sulfuric acid, nitric acid and ammonia in different atmospheric environments[8-11]. These findings indicate that atmospheric NPF is governed by a complex interplay of precursor vapours, molecular interactions and environmental conditions, rather than a single universal nucleation mechanism. Indeed, recent global modeling demonstrated that the dominant nucleation mechanisms vary systematically across tropical rainforest, anthropogenically perturbed and marine environments, highlighting the inability of any single precursor system to account for particle formation across all atmospheric regimes[12]. This complexity poses a fundamental challenge for molecular-level investigations, which must account for the diverse cluster compositions, configurations and chemical interactions involved in atmospheric nucleation.

Theoretical investigations of NPF commonly rely on cluster dynamics models, which describe the evolution of molecular cluster populations by solving birth-death equations that account for cluster formation and evaporation, such as the Atmospheric Cluster Dynamics Code (ACDC)[13] and the ternary ion-mediated nucleation (TIMN) model[14]. We have previously combined quantum chemical calculations with cluster dynamics modeling to investigate the contributions of several nucleation pathways in polar marine environments, including ethylenediamine-iodic acid[15], MSA-formic acid-ethanolamine[16], and iodine oxoacids-halogen oxyacids[17]. In cluster dynamics models, the maximum cluster size must be sufficiently large to encompass the critical nucleation region and minimize finite-size effects associated with the upper boundary of the cluster population[18]. To balance computational cost and accuracy, clusters containing up to eight molecules (~1 nm) are often considered, which may be sufficient to capture the critical clusters in certain nucleation systems. However, this size range does not necessarily encompass the subsequent growth of molecular clusters towards experimentally detectable particles (~2 nm)[6]. Extending quantum chemical calculations to larger clusters presents substantial computational challenges. As cluster size increases, the number of accessible conformations and isomers grows rapidly, while the computational cost of high-level quantum chemical calculations further limits comprehensive structural sampling. These challenges are compounded in multicomponent systems, where the coexistence of multiple nucleation precursors leads to a rapidly expanding compositional space. Consequently, although quantum-chemistry-based cluster dynamics models have successfully described a range of multicomponent nucleation systems, systematically extending these approaches to larger clusters and increasingly complex precursor mixtures remains computationally demanding.

Machine-learning interatomic potentials (MLIPs) offer a computationally efficient approach to approximating the potential energy surfaces of molecular clusters. We have previously developed MLIPs specifically for atmospheric nucleation and, for the first time, incorporated MLIP-derived collision rate corrections into nucleation simulations[19]. We have also evaluated the applicability of the general-purpose ANI-2x model to molecular cluster systems[20]. Elm and co-workers established the Atmospheric

Cluster Database (ACDB)[21, 22], an open-source dataset for atmospheric nucleation. They also investigated machine-learning approaches including kernel ridge regression (KRR)[23], PaiNN[23] and k-nearest neighbours (KNN)[24], to improve predictive performance. A Perspective published in *Nature Computational Science* also highlighted the challenges of MLIP extrapolation across increasing system sizes, diverse atomic configurations, and previously unseen molecules and interactions[25]. Pretraining-fine-tuning provides a promising transfer-learning strategy that has been widely adopted in computer vision, biomedicine and chemistry[26-28]. Recent advances in large atomic models (LAMs), enabled by pretraining on large-scale atomistic datasets and fine-tuning on special chemical and materials systems, have demonstrated the potential of this approach to improve model transferability and predictive performance[29-35]. Despite recent advances in large atomic models, their applicability to atmospheric molecular clusters remains insufficiently understood. Three questions are particularly important. First, to what extent can pretrained interatomic potentials extrapolate beyond the cluster sizes represented in their fine-tuning datasets? Second, can the learned representations transfer to previously unseen cluster compositions and molecular species involving different chemical environments and intermolecular interactions? Third, how does the amount of target-domain data influence the effectiveness of fine-tuning relative to training from scratch? Addressing these questions is essential for determining whether pretrained MLIPs can provide a scalable computational framework for atmospheric cluster simulations.

Here we systematically investigate the transferability of three pretrained models to atmospheric molecular clusters using a pretraining-fine-tuning strategy. By comparing fine-tuned and from-scratch models under consistent training conditions, we evaluate their predictive performance across multiple cluster systems and examine its dependence on the amount of fine-tuning data. We further assess transferability to larger clusters, previously unseen multicomponent compositions and base molecules absent from the fine-tuning dataset. Finally, we apply the best-performing model to configurational sampling of sulfuric acid-piperazine clusters to explore size-dependent changes in molecular organization and intermolecular interactions. Together, these analyses provide a systematic assessment of the capabilities and limitations of pretrained MLIPs for atmospheric cluster simulations.

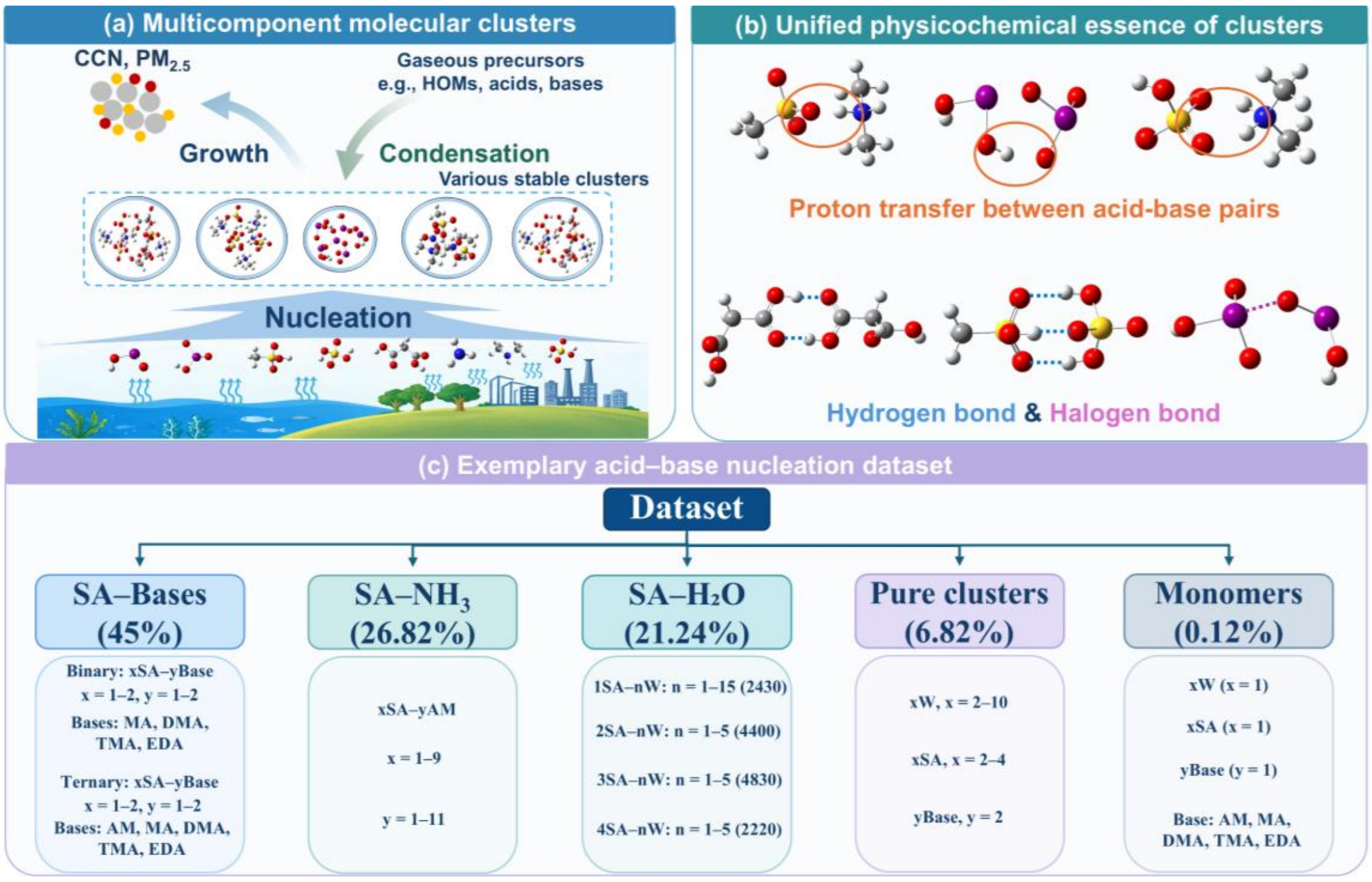

**Fig. 1. Chemical diversity and unified physicochemical essence of atmospheric multicomponent clusters. (a,b) illustrate the chemical diversity of atmospheric nucleation and the recurring physicochemical motifs shared by different systems (c) summarizes the fine-tuning dataset.**

## 2. Methods

### 2.1 Data set construction

Given the dominant contribution of sulfuric acid (SA) to atmospheric nucleation[36-38], this study focuses on clusters formed by SA with inorganic species, including water (W) and ammonia (AM), and organic bases such as methylamine (MA), dimethylamine (DMA), trimethylamine (TMA), and ethylenediamine (EDA). As illustrated in **Fig. 1 (c)**, the dataset comprises five categories: SA-Base, SA-$NH_3$, SA-$H_2O$, pure clusters and monomers. Small binary and ternary SA-base clusters containing up to four molecules account for 45% of the dataset, while larger SA-$NH_3$ and SA-$H_2O$ clusters account for another 48%. Pure clusters and monomers are also represented. Overall, the dataset spans the characteristic size range of NPF, from individual molecules to larger clusters containing approximately 20 molecules[39], providing a basis for learning the potential energy surfaces (PES) across NPF. Initial cluster structures were obtained from ACDB database[21, 22, 40-42], which provides extensive structural data covering diverse nucleation precursors, cluster compositions and sizes. The dataset also includes both equilibrium and non-equilibrium geometries, which are essential for improving the model’s ability to extrapolate to structures beyond the training data[25, 40]. The dataset was split into training and validation set with 9:1 and relabeled at the B97-3c level. The detailed dataset compositions are provided in **Supplementary Table 1.**

To systematically evaluate the predictive accuracy and extrapolation capabilities of the model, we constructed three additional test sets: multiple systems and sizes, extrapolation to new cluster size and combinations, and extrapolation to new cluster composition extrapolation. The first test set covers a range of cluster sizes for $(SA)_x(MA)_y$, $(SA)_x(DMA)_y$, $(SA)_x(TMA)_y$, $(SA)_x(EDA)_y$, $(SA)_x(AM)_y(DMA)_z$, $(SA)_x(W)_y$, $(SA)_x(AM)_y$. The second includes the same chemical systems but features cluster sizes and molecular cluster combinations not represented in the training or validation sets. The third evaluates extrapolation to previously unseen base molecules, including piperazine (PZ), monomethyl-ethylenediamine (ME-DA), tri-methylethylene-diamine (TRI-ME-DA), N-methyl diethanol amine (MDEA) and mono-ethanolamine (MEA).

For each cluster composition and size included in the test sets, molecular dynamics (MD) simulations were performed at 300 K in the canonical (NVT) ensemble using the Atomic Simulation Environment (ASE) and deepmd.calculator. For each composition or size, 100 configurations were sampled at 1 ps intervals from the trajectory of 100 ps. All structures were consistently labelled with reference energies and atomic forces using ORCA[43] at the B97-3c level. The B97-3c method has been rigorously benchmarked for atmospheric clusters, offering a favorable balance between accuracy and computational cost, including for large systems[44]. The distributions of reference energies across all test sets are presented in Supplementary Figs. 2-5. These distributions encompass a broad range of low- and high-energy configurations, enabling a comprehensive assessment of the model's predictive performance across diverse regions of the potential energy surface.

## 2.2 Neural network model

In this study, we selected three pretrained models based on DPA2, DPA3 and DPA4 architectures released by the DeePMD team[29, 46, 47]. Their pretraining datasets consist of broadly comparable datasets covering diverse systems, including alloys, materials, metals, water, organic molecules and halogens, with reference data generated at different density functional theory (DFT) levels and spanning nearly the entire periodic table. DPA2 uses an initial local-environment embedding with a cutoff 9.0 Å, up to 120 neighbours, and embedding layers of 25, 50 and 100 nodes. This is followed by 12 Repformer layers operating within a 4.0 Å cutoff and using up to 40 neighbours; the Repformer feature dimensions are 128 for *g1* and 32 for *g2*. The fitting network has three layers of 240 nodes each. DPA3 uses a 16-layer RepFlow message-passing descriptor with node, edge and angular feature dimensions of 128, 64 and 32, respectively. Its edge and angular cutoffs are 6.0 and 4.0 Å, with configured neighbour selections of up to 1,200 edges and 300 angular neighbours. Dynamic neighbour selection is enabled, and the activation function is configured as silut=3.0. DPA4 uses the SeZM descriptor, with a 6.0 Å cutoff, up to 512 selected neighbours, 64 channels, 16 radial basis functions, a maximum angular degree of $l=4$, and three message-passing blocks. Charge and spin conditioning is enabled. The fitting-network configuration differs from those of DPA2 and DPA3.

For each pretrained models, we performed both fine-tuning of the pretrained model and training from-scratch using the same atmospheric nucleation cluster dataset and training hyperparameters. We jointly optimize energies and forces. For DPA2 and DPA3, the energy-loss prefactor increases from 0.02 to 1, while the force-loss prefactor decreases from 1,000 to 1; the virial-loss prefactor is zero. For DPA4, the energy, force and virial prefactors are held constant at 20, 100 and 5, respectively. The DPA2 learning rate decays exponentially from $2 \times 10^{-4}$ to $3.51 \times 10^{-8}$, and the DPA3 learning rate from $1 \times 10^{-3}$ to $3 \times 10^{-5}$, with a decay parameter of 5,000 steps for both. DPA4 uses a warmup–stable–decay schedule, with a peak learning rate of $1 \times 10^{-4}$, a warmup of 5,000 steps starting at 20% of the peak rate, and linear decay to $1 \times 10^{-6}$ over the configured decay phase. DPA4 is optimized using HybridMuon with a weight decay of $1 \times 10^{-3}$. Every training consisted of $10^6$ optimization steps with a batch size of one configuration batch, a maximum gradient norm of 5.0 and random seed 10. Training output was recorded every 100 steps, and checkpoints were saved every 2,000 steps.

We also examined the effect of fine-tuning dataset size on the accuracy of fine-tuned models and models trained from-scratch. We used 25%, 50%, and 100% of the fine-tuning dataset under same hyperparameters. These subsets preserved the cluster types and sizes and differed only in the number of structures. All fine-tuning and training procedures were conducted using the DeePMD-kit package[48-50].

To evaluate the predictive ability of the model, RMSEs and MAEs were calculated for the cluster electronic binding energy ($\Delta E$, kcal/mol) and force ($F$, kcal/mol/Å). $\Delta E$ is calculated as:

$$\Delta E = E_{\text{cluster}} - \Sigma E_{\text{monomer}} \tag{1}$$

$E_{\text{cluster}}$ is the electronic energy of cluster, while $E_{\text{monomer}}$ is the electronic energy of monomer.

## 2.3 MLIP-enhanced configurational sampling and structural analysis

We studied the $(SA)_n(PZ)_n$ system (1:1 acid–base ratio), with n from 1 to 10. To obtain reliable low-energy cluster structures, we employed the following configurational sampling workflow. First, ABCluster[51, 52], was used to explore the PES and search for low-energy conformers. A total of 10,000 local minima generated from 10 parallel runs were saved as initial geometries for further optimization at the GFN1-xTB level[53]. The ABCluster parameters were set as follows: lm (local minima) = 1000, gen (maximal generations) = 320, sc (scout) = 4, pop (population) = 1280. These parameters are essential for obtaining reliable configurational space and have been thoroughly benchmarked. Given the strong basicity of PZ, proton transfer occurs upon binding with SA, and previous studies have shown that clusters containing ionic monomers often have lower energies than those containing neutral monomers[54]. Because energy calculations at the GFN1-xTB level are of limited reliability, we additionally performed DFT-level electronic energy calculations on the clusters obtained from ABCluster using the model developed in this study and selected the 1000 lowest-energy structures. These structures were then optimized using ASE together with the MLIP developed in this study and the BFGS optimizer for up to 600 steps. The convergence criteria were an energy tolerance change of $1.36 \text{ x } 10^{-4}$ eV and a maximum force of 0.015 eV/Å, consistent with the ORCA convergence criteria. Finally, the lowest-energy structure was selected as the most favorable cluster for each size. We then analyzed the variation in electronic energy across $(SA)_n(PZ)_n$ (n = 1–10).

To evaluate the stabilization processes occurring during cluster growth, we calculate the size-averaged binding energies ($\Delta E$/n) of each cluster, which represents the binding-energy contribution per monomer. This quantity provides insight into the average binding properties of the cluster and yields indirect evidence on the energy of monomer addition. In addition, we also analyzed the total number of hydrogen bonds and the proportion of hydrogen bond types during the evolution of the cluster. The hydrogen bonding criterion used in this article is 3.50 Å and 150°. For the wave function analyzes, we employed the modified independent gradient model (mIGM)[55, 56] analysis of the low-energy cluster conformer, as implemented in the Multiwfn package[57, 58].

## 3. Results

The pretrained DPA2, DPA3 and DPA4 models (DPA-2.2.0-v3.0.0b3, DPA-3.1-3M and DPA4-beta.pt, respectively) were fine-tuned and trained from-scratch for one million steps under the same dataset and hyperparameters as describe in Methods section. The loss and learning-rate schedules during fine-tuning and training from-scratch are shown in **Supplementary Fig. 1**. The training and validation RMSE curves for energy and forces showed no apparent signs of overfitting. As shown in **Supplementary Table 2**, after one million training steps, the fine-tuned models generally achieved lower validation RMSEs for both energy and forces than from-scratch counterparts. Validation RMSEs also generally decreased with increasing model generation, from DPA2 to DPA3 and DPA4. The predictive performance of the fine-tuned and from-scratch models was further evaluated across the different test sets, as described below.

### 3.1 Fine-tuning performance across cluster compositions and sizes

We first evaluated model performance across different cluster types and sizes represented in the training dataset using the multiple systems and sizes test set. The upper panel of **Fig. 2** shows the mean absolute errors (MAEs) in binding energy ($\Delta E$, kcal/mol) and force ($F$, kcal/mol/Å) for the best-performing model fine-tuned from the DPA4 pretrain model across seven nucleation systems and a range of cluster sizes. The median MAEs for both properties were between 0 and 0.2 across all tested systems and cluster sizes. Even across the full distribution of individual test structures, the MAEs remained within 0-0.4, well below the chemical accuracy threshold of 1 kcal/mol (Supplementary Table 3, DPA4 finetune column). These results demonstrate that the fine-tuned model achieves high predictive accuracy across diverse cluster systems and sizes. The observed errors are comparable to values reported for PaiNN-based models, although differences in datasets and evaluation protocols preclude a direct ranking[23, 59]. Nevertheless, for the $(SA)_n(AM)_n$ and $(SA)_n(W)_n$ systems, the RMSE increased gradually with cluster size. This deterioration may reflect not only the accumulation of errors with increasing atom count, but also the broader diversity of local atomic environments, more complex hydrogen-bond networks, stronger many-body cooperativity and rapidly expanding configurational space in larger clusters.

In addition, we compared the predictive accuracy of the fine-tuned and from-scratch models across the test sets. The lower panel of **Fig. 2** shows the ratios of the MAEs for $\Delta E$ and $F$ between fine-tuning and from-scratch DPA2, DPA3 and DPA4 models. Lower ratios indicate greater improvements in predictive accuracy through fine-tuning. For DPA2 and DPA3, fine-tuning consistently improved force predictions across all cluster types and sizes, whereas improvements in binding-energy predictions were observed for most, but not all systems such as $(SA)_1(AM)_1$, $(SA)_2(MA)_2$ and $(SA)_7(AM)_7$. Median reductions in $\Delta E$ are 33% (a range of −8-85%, IQR 23-51%) for DPA2, 78% (a range of −7-93%, IQR 69-83%) for DPA3 and 69% (a range of 11-89%, IQR 50-77%) for DPA4. The corresponding force reductions are 31% (a range of 24-48%, IQR 29-33%) for DPA2, 82% (a range of 82-83%, IQR 79-85%) for DPA3 and 57% (a range of 53-58%, IQR 47-62%) for DPA4. The IQR represents interquartile range.

Then, we further tested the improvement in prediction accuracy of fine-tuning relative to from-scratch training under different percentages of fine-tuning data, as described in Methods section. The corresponding results were summarized in **Supplementary Table 4**. We found that with 25% of the fine-tuning dataset, fine-tuning did not achieve prediction accuracy as high as from-scratch training for most cluster systems and sizes, and it outperformed from-scratch training only for almost all dimer clusters. At 50% fine-tuning data, the prediction accuracy for most cluster systems and sizes exceeded that of from-scratch training, and at 100%, the prediction accuracy exceeded that of from-scratch training for all cluster systems and sizes. These results indicate that when the dataset is small, fine-tuning cannot effectively adapt pretrained models that retain a large amount of existing knowledge. In addition, different cluster systems, sizes, and pretrained models have different requirements for the size of the fine-tuning dataset. Given the complexity of the types and sizes of atmospheric clusters, as well as the varying responses of fine-tuning to these factors, it is difficult to define a unified fine-tuning dataset size threshold that covers various atmospheric nucleation clusters. Nevertheless, based on our current results, we suggest that the fine-tuning dataset should contain sufficient numbers of clusters of various types and sizes to ensure the broad transferability and accuracy of the fine-tuned model.

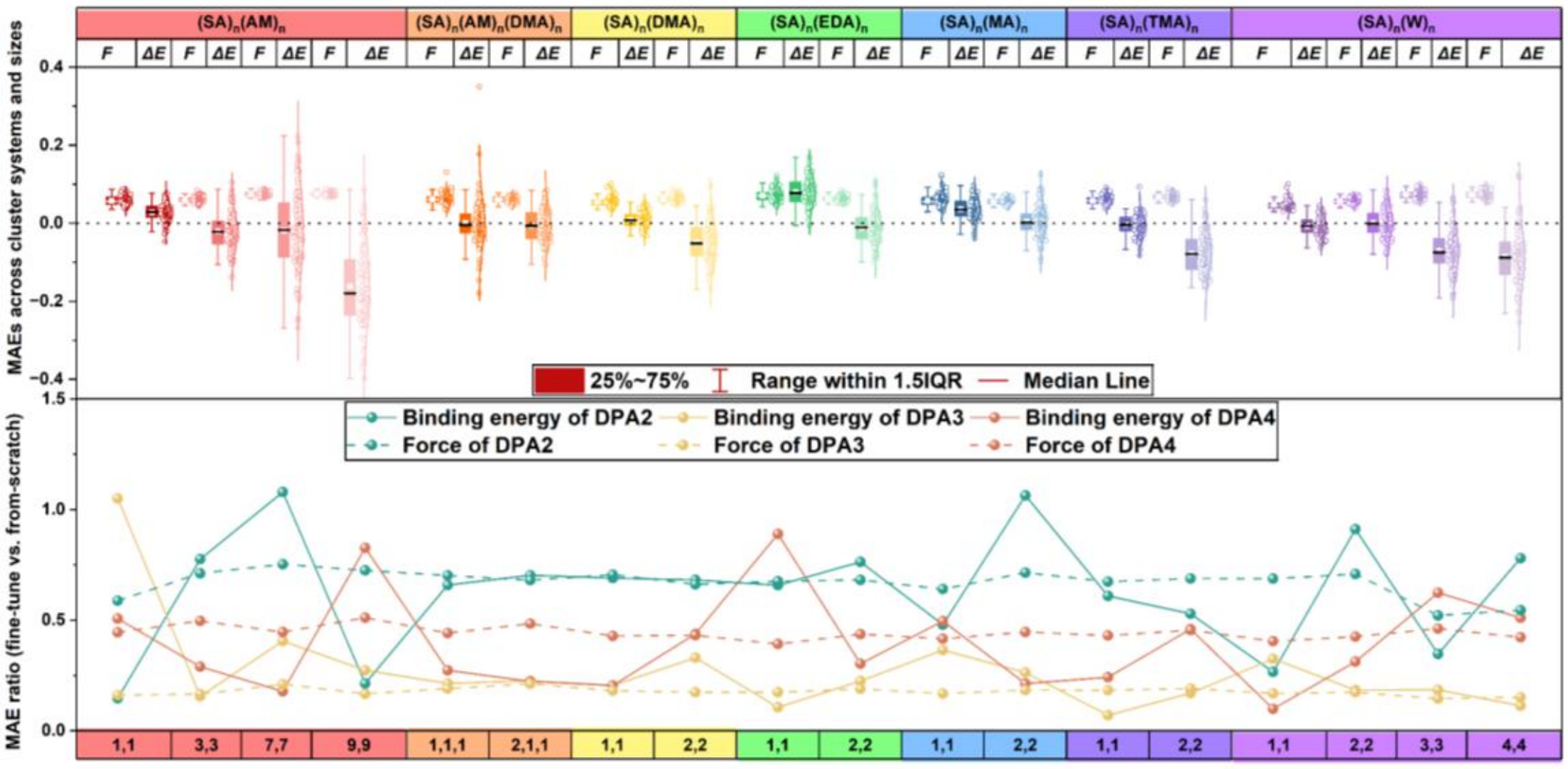

**Fig. 2. Performance distribution of the DPA4-fine-tuned MLIP across cluster compositions and sizes. The upper panel shows the distributions of mean absolute errors (MAEs) in binding energy ($\Delta E$) and forces ($F$). Boxes denote the interquartile range (25th–75th percentiles), whiskers represent 1.5×IQR, and horizontal lines mark the median. The lower panel shows the ratios of MAEs for fine-tuned and from-scratch models; values below 1 indicate lower errors after fine-tuning.**

In the following results, we use only the best-performing DPA4 fine-tuned model for further evaluation and for simulations of cluster formation and growth.

## 3.2 Extrapolating to larger cluster sizes and unseen combinations

We evaluated the MLIP on the new cluster size and combinations extrapolation test set, which covers seven cluster systems at sizes beyond the training range (upper panel of **Fig. 3** and **Supplementary Fig. 6**). For most extrapolated clusters containing eight molecules, the MAEs in $\Delta E$ and $F$ remained within 0-0.2. A notable exception was $(SA)_4(EDA)_4$, for which the $MAE_{\Delta E}$ increased to 0.95 ± 0.12 kcal/mol, $MAE_F$ increased to 0.11 ± 0.01kcal/mol/Å. This loss of accuracy is consistent with previous findings by Knattrup et al.[40]. EDA is a chain-like flexible molecule containing an ethyl skeleton and two amino groups. Incorporating it into a cluster introduces a broad conformational space. However, the training set contained at most two EDA molecules per cluster, which is insufficient to represent the conformational complexity of $(SA)_4(EDA)_4$. This mismatch limits extrapolation to larger EDA-containing clusters. Increasing the representation of larger $(SA)_n(EDA)_n$ clusters in the training data may improve predictive performance.

We further extended size extrapolation for the $(SA)_n(DMA)_n$ and $(SA)_n(AM)_n$ system to 15 and 30 acid-base pairs, corresponding to 30 and 60 molecules, respectively. For $(SA)_n(DMA)_n$, prediction errors increased non-monotonically with cluster size, from $(SA)_4(DMA)_4$ to $(SA)_{15}(DMA)_{15}$, but almost remained within chemical accuracy, with $MAE_{max,\Delta E}$=0.90 ± 0.22 kcal/mol, $MAE_{max,F}$=0.11 ± 0.01kcal/mol/Å for $(SA)_{10}(DMA)_{10}$. The number of atoms increased from 68 in $(SA)_4(DMA)_4$ to 255 in $(SA)_{15}(DMA)_{15}$ and the $MAE_{\Delta E}$ from 0.29 to 0.63 kcal/mol, and the $MAE_F$ from 0.07 to 0.12 kcal/mol/Å. This relatively modest increase suggests that error accumulation with atom count alone cannot fully explain the deterioration in accuracy. A similar trend was observed for $(SA)_n(AM)_n$. At 20 acid-base pairs, the $MAE_{\Delta E}$=0.72 ± 0.35 kcal/mol remained within chemical accuracy, and $MAE_F$=0.15 ± 0.02 kcal/mol/Å. At 30 acid-base pairs, the energy MAE increased to $MAE_{\Delta E}$=2.50 ± 0.44 kcal/mol, $MAE_F$=0.19 ± 0.03 kcal/mol/Å.

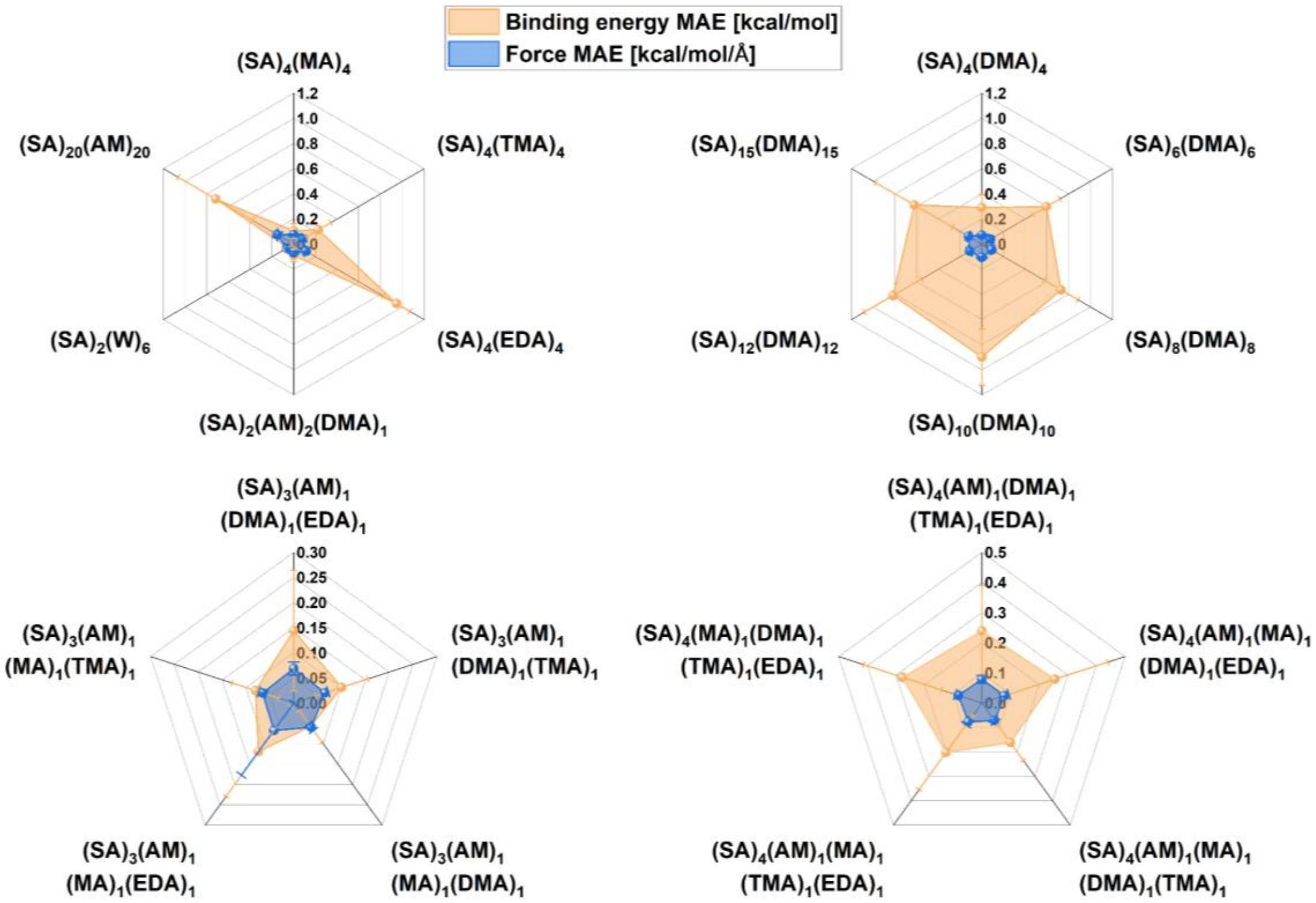

**Fig. 3. Extrapolation performance across larger cluster sizes and unseen chemical compositions. The upper panels show size extrapolation beyond the sizes represented in the fine-tuning dataset. The lower panels show predictions for cluster compositions/stoichiometries absent from that dataset. Orange and blue polygons represent binding-energy and force MAEs, respectively. The error bars show the standard deviation.**

Because our training dataset encompasses diverse cluster types and sizes, it is expected to capture a broad range of intermolecular interactions, including different hydrogen-bonding motifs, and thus enable accurate predictions for previously unseen cluster combinations. To test this hypothesis, we evaluated the model on quaternary and quinary clusters whose combinations were absent from the training set, as shown in the lower panel of **Fig. 3.** Interestingly, the model exhibited high predictive accuracy for quaternary clusters, ($MAE_{max,\Delta E}$=0.14 ± 0.12 kcal/mol, $MAE_{max,F}$=0.07 ± 0.01 kcal/mol/Å). Although the errors increased slightly for quinary clusters, accuracy remained high ($MAE_{max,\Delta E}$=0.28 ± 0.14 kcal/mol, $MAE_{max,F}$=0.08 ± 0.01 kcal/mol/Å). Furthermore, the inclusion of EDA increased errors for quaternary and quinary clusters, as exemplified by $(SA)_1(AM)_1(DMA)_1(EDA)_1$ and $(SA)_1(AM)_1(MA)_1(EDA)_1$, further highlighting the influence of molecular flexibility on the conformational space of atmospheric clusters[23, 60].

## 3.3 Transfer to clusters containing previously unseen base molecules

A key objective of MLIPs is to predict systems beyond the training domain, a task that remains challenging and often requires large-scale, foundation models trained on extensive datasets. Such models, including UMA[31] and the pretrained models used in this study[29, 46, 47], aim to predict a broad range of chemical systems composed of elements represented in their training data. However, their substantial computational cost and the lack of rigorous, standardized benchmarks in atmospheric nucleation make their performance in this field difficult to assess. Fine-tuning offers an alternative by leveraging the broad chemical knowledge encoded in pretrained models while adapting their PESs to nucleation-specific environments using relatively small, domain-specific datasets.

To assess whether our model could transfer to previously unseen molecular species composed of elements represented in the training set, we constructed a new cluster compositions extrapolation test set comprising SA clusters with five amines absent from the training data. As shown in **Fig. 4**, the model achieved chemical accuracy in $MAE_{\Delta E}$ and obtained low $MAE_F$ for clusters containing PZ, ME-DA and TRI-MEDA. Notably, chemical accuracy was maintained for the SA-PZ system up to $(SA)_3(PZ)_3$. Due to the presence of a large number of SA-alkylamine (MA, DMA, TMA, EDA) cluster structures in our training set, the model has already learned well about the cluster chemical environment of these alkylamines. These molecules share certain structural motifs, such as $RCH_2$-HN-$CH_2R$ (R=H or $CH_3$) and $R_2N$-$CH_2$-$CH_2$-$NR_2$ (R=H or $CH_3$), which may enable the model to transfer learned chemical information to unseen amines. Remarkably, the model also showed near-chemical accuracy for SA clusters containing hydroxyl-functionalized amines (alkanolamines). For $(SA)_1(MDEA)_1$, the maximum MAEs were 1.61 ± 0.88 kcal/mol for $\Delta E$, 1.72 ± 0.18 kcal/mol/Å for $F$, whereas for $(SA)_1(MEA)_1$, the corresponding values were 1.02 ± 0.63 kcal/mol and 1.41 ± 0.18 kcal/mol/Å. These results indicate that our model exhibits transferability to previously unseen molecular systems, but does not yet cover the full chemical diversity of atmospheric nucleation precursors.

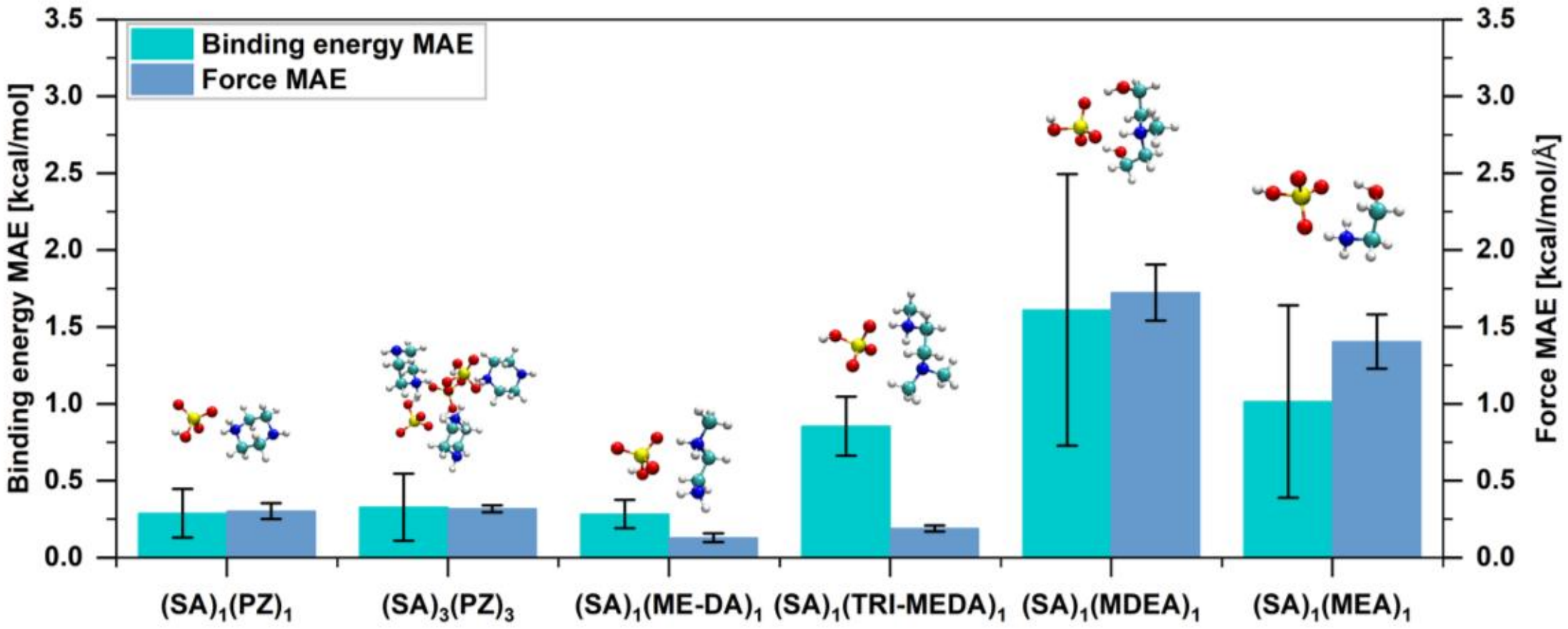

**Fig. 4. Transferability of MLIPs to clusters with unseen base molecules. The left and right axes show MAEs in binding energy and forces, respectively. Unknown cluster base includes PZ, ME-DA, TRI-ME-DA, MDEA, MEA. The error bars show the standard deviation.**

## 3.4 Identification of particle-like structural organization

Using MLIP-assisted configurational sampling, we obtained minimum-energy structures of SA-PZ clusters of different sizes and investigated their structural evolution towards particle-like configurations at 0 K. We first examined the size dependence of the total and size-averaged binding energies, as shown in **Fig. 5 (a)**. As the cluster size increases, the total binding energy decreases approximately linearly, indicating progressive stabilization upon the successive addition of SA-PZ pairs once the $(SA)_2(PZ)_2$ cluster has formed. In contrast, the size-averaged binding energy exhibits a markedly nonlinear decrease. The most pronounced reduction occurs between $(SA)_1(PZ)_1$ and $(SA)_2(PZ)_2$, followed by a gradual levelling-off as the cluster grows to $(SA)_9(PZ)_9$ and $(SA)_{10}(PZ)_{10}$. This behaviour suggests that the cluster structure becomes progressively stabilized beyond $(SA)_2(PZ)_2$, with the incorporation of additional SA-PZ pairs contributing increasingly to the stabilization of the existing framework rather than substantially altering its overall structural organization. Such a trend may indicate the emergence of particle-like structural characteristics during cluster growth. The structural evolution provides further insight into this process, as shown in Supplementary **Fig. 8**. For clusters smaller than $(SA)_5(PZ)_5$, SA and PZ molecules are relatively loosely distributed, without a well-defined solvation structure. At $(SA)_6(PZ)_6$, a $PZH^+$ ion becomes partially enclosed by the surrounding SA and PZ molecules. With further cluster growth, this ion becomes increasingly encapsulated, eventually being fully surrounded by the surrounding molecules at $(SA)_{10}(PZ)_{10}$, thereby forming a distinct solvation shell with an embedded cage-like structure. On the basis of these structural features, we propose that particle-like structural organization in the $(SA)_n(PZ)_n$ system begins to emerge at approximately $(SA)_6(PZ)_6$, at a smaller cluster size than that observed for the SA-DMA, SA-TMA, and SA-AM systems.

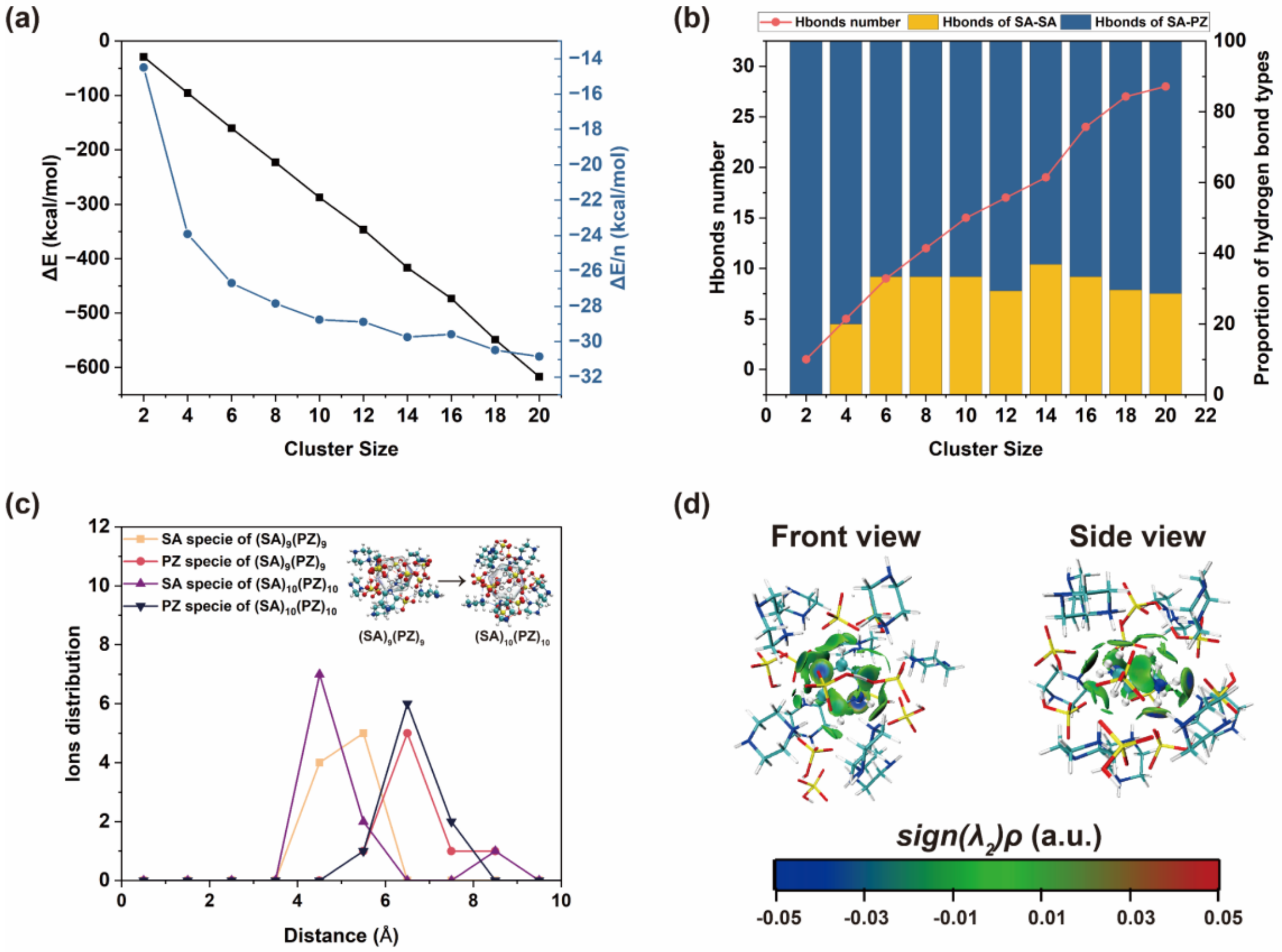

**Fig. 5. Formation and growth of $(SA)_n(PZ)_n$ (n=1~10) revealed by MLIP-accelerated conformational sampling. (a) Total and size-averaged binding energies of $(SA)_n(PZ)_n$ clusters as a function of cluster size. (b) Total number of hydrogen bonds (Hbonds) and relative contributions of different hydrogen-bonding types across the $(SA)_n(PZ)_n$ clusters. (c) Spatial distributions of ions in the $(SA)_9(PZ)_9$ and $(SA)_{10}(PZ)_{10}$ clusters. (d). Modified independent gradient model (mIGM) analysis of the $(SA)_{10}(PZ)_{10}$ cluster. The isovalue is set to 0.01.**

To elucidate the molecular interactions underlying the observed changes in binding energy, we further examined the evolution of the hydrogen-bond network and proton-transfer patterns during cluster growth. As shown in **Fig. 5 (b)**, the total number of hydrogen bonds increases with cluster size, although the increase does not follow a strictly linear trend. An analysis of the contributions from different hydrogen-bond types reveals that SA-PZ interactions account for the majority of hydrogen bonds, whereas SA-SA interactions contribute a smaller but non-negligible fraction. Notably, SA-SA hydrogen bonds persist once the number of SA molecules exceeds two. Beyond $(SA)_3(PZ)_3$, their contribution remains approximately 30% of the total hydrogen bonds and remains nearly constant as the cluster develops increasingly particle-like structural characteristics. The size-averaged hydrogen-bond population further reveals that the most substantial changes occur during the initial growth stage, before $(SA)_3(PZ)_3$, as shown in **Supplementary Fig. 9**. Beyond this size, the contribution of each additional SA-PZ pair to the hydrogen-bond network becomes relatively stable. These observations suggest that SA-SA interactions play an important role in the reconstruction of the hydrogen-bond network during the early stages of SA-PZ cluster growth and may also contribute to the size-dependent variations in binding energy. More broadly, these results highlight the potentially non-negligible contribution of SA-SA hydrogen bonding to the stabilization and growth of SA-containing nucleation clusters, which may be overlooked when considering only acid-base interactions. We next investigated proton transfer during cluster growth. As summarized in the **Supplementary Table 5**, the number of proton-transfer events increases by one with the incorporation of each additional SA-PZ pair before $(SA)_9(PZ)_9$. Fully deprotonated $SO_4^{2-}$ and doubly protonated $PZH_2^{2+}$ ions are observed only in the $(SA)_9(PZ)_9$ and $(SA)_{10}(PZ)_{10}$ clusters. However, the emergence of these highly proton-transferred species does not coincide with a pronounced change in the size-averaged binding energy. This suggests that, although proton transfer contributes to the charge redistribution and molecular organization within the clusters, the overall energetic stabilization during the later stages of growth is not governed solely by the extent of proton transfer.

Finally, to gain insight into the possible structural characteristics of larger SA-PZ particles, we examined the molecular organization of the $(SA)_{10}(PZ)_{10}$ cluster. The ion position distributions of SA ($HSO_4^-$ or $SO_4^{2-}$) and PZ ($PZH^+$ or $PZH_2^{2+}$) specie relative to the central solvated PZ specie ($PZH_2^{2+}$) are presented in **Fig. 5 (c)**. SA molecules exhibit shorter characteristic distances from the central PZ molecule than the surrounding PZ molecules. This spatial arrangement is consistent with the requirement for solvation PZ to form hydrogen bonds with SA to reach a stable state. A similar molecular distribution is observed in the $(SA)_9(PZ)_9$ cluster, suggesting that this organization may represent a recurring solvation motif during SA-PZ particle growth, with SA and PZ molecules occupying distinct spatial distributions around the central solvated PZ species. Furthermore, modified independent gradient model (mIGM) analysis was performed to characterize the non-covalent interactions between the central solvated PZ molecule and its surrounding molecules as described in Methods section. The $sign(\lambda_2)\rho$ function is relative to the second eigenvalue of the electron-density Hessian ($\lambda_2$) and electron density ($\rho$), which provides a useful descriptor for distinguishing different types of non-covalent interactions[55, 56]. Negative values of $sign(\lambda_2)\rho$ indicate attractive interactions, values close to zero are generally associated with weak van der Waals interactions, whereas positive values indicate repulsive interactions. As shown in **Fig. 5 (d)**, the analysis reveals two major types of attractive interactions between the central PZ species and its surroundings: hydrogen bonding and van der Waals interactions. In contrast, no pronounced interactions are observed between the central PZ molecule and the surrounding PZ molecules. These findings further support the proposed solvation arrangement and suggest that the preferential association of SA with the central PZ species plays an important role in determining the molecular organization of larger SA-PZ clusters.

Overall, the growth of SA-PZ clusters involves an early-stage reconstruction of the hydrogen-bond network, followed by the progressive development of a solvation structure around protonated PZ species. The persistent contribution of SA-SA interactions, together with the dominant SA-PZ interactions, provides a molecular-level picture of the structural stabilization and growth of SA-PZ clusters, offering insights into the possible molecular organization of larger SA-PZ particles.

## 4. Discussion

Atmospheric nucleation involves diverse chemical compositions and cluster sizes, making the quantum-chemical characterization of cluster thermodynamics computationally expensive. Although MLIPs provide an efficient means of representing cluster potential-energy surfaces, their transferability remains challenging when extrapolating to larger clusters, unseen configurations and chemical compositions[25]. This study demonstrates the potential of pretraining–fine-tuning strategies to improve the transferability of MLIPs to atmospheric molecular clusters with diverse chemical compositions and sizes. More broadly, our results highlight that the successful application of pretrained MLIPs to a new chemical domain requires not only transferable representations learned during pretraining, but also sufficient adaptation to the structural and chemical characteristics of the target systems. This distinction is particularly important for atmospheric clusters, where variations in molecular composition, cluster size, and molecular flexibility give rise to a diverse configurational space.

Despite the substantial improvements achieved through fine-tuning, model performance is not uniform across chemical systems and extrapolation regimes. Although pretraining provides a useful foundation for transfer, it does not guarantee improved predictions when the fine-tuning dataset is insufficient. Moreover, the amount of training data alone may not fully characterize the quality of model adaptation, as the representation of relevant molecular configurations and chemical environments is also important. These observations suggest that establishing reliable foundation model for atmospheric cluster systems requires careful consideration of both data quantity and configurational coverage, rather than relying solely on the generality of the pretrained model. Determining how to efficiently construct representative training datasets for increasingly diverse cluster systems remains an important challenge.

The application to previously unexplored sulfuric acid–piperazine clusters further illustrate how transferable model can facilitate the investigation of complex molecular assemblies. By enabling extensive configurational sampling, the approach provides an opportunity to examine structural organization and intermolecular interactions across cluster sizes. Such applications demonstrate the potential of foundation model not only as efficient approximations to quantum-chemical calculations, but also as practical tools for exploring molecular systems whose configurational complexity makes exhaustive first-principles sampling computationally demanding. Nevertheless, the structures discussed here should be interpreted within the scope of the configurational sampling and energy-minimization procedures employed, rather than as a complete description of finite-temperature cluster dynamics or nucleation pathways.

Several challenges remain before this approach can be extended to a broader range of atmospheric systems. In particular, the description of long-range electrostatic and dispersion interactions, together with the representation of diverse molecular conformations and chemical environments, may become increasingly important for larger and more compositionally complex clusters. Future developments could therefore combine transferable pretrained representations with more explicit treatments of long-range interactions and systematic strategies for improving configurational coverage. Furthermore, evaluating model performance through thermodynamic and dynamical observables, in addition to energy and force errors, will be essential for establishing the reliability of foundation-model-based simulations of atmospheric nucleation. Overall, this work provides a framework for adapting general-purpose pretrained interatomic potentials to atmospheric molecular clusters, while highlighting the importance of target-domain data and the need for further validation across increasingly complex chemical systems.

## Associated content

The Supporting Information is available free of charge

.

## Author information

Complete contact information is available

## Acknowledgments

The work was carried out at National Supercomputer Center in Tianjin, and the calculations were performed on Tianhe new generation supercomputer. This work is also supported by the Supercomputing Center of Nankai University (NKSC).

**Funding:** This research was funded by National Natural Science Foundation of China (42477111), LAC/CMA (2026A04), the Fundamental Research Funds for the Central Universities of China (63263210, 63253201, 63251191), Tianjin Natural Science Foundation (24JCYBJC01700), Tianjin Key Research and Development Project (24YFXTHZ00070), National key research and development program of China (2022YFE0135000) and The Natural Science Foundation of Tianjin (23JCJQJC00170).

**Author contributions**: Y.L. trained the MLIP, performed the cluster configurational sampling, analyzed the data and drafted the manuscript. X.B., X.S., R.Y., W.X., Y.J., Y.C. and S.Z. helped write and edit the paper. H.M. improved the terminology expressions of the manuscript. J.P. and S.J. led the conceptualization, methodology development, supervision, and critical revision.

**Competing interests:** The authors declare no competing financial interest.

**Data Availability Statement:** All study data are included in the article and/or SI Appendix.

## References

1. Lian, Y.*, et al.* Atmospheric Aerosol Nucleation: A Methodological Review of Theoretical Calculations and Molecular Simulation. *Environmental Science: Atmospheres.* **6**, 810–830 (2026).
2. Dunne, E. M.*, et al.* Global atmospheric particle formation from CERN CLOUD measurements. *Science.* **354**, 1119-1124 (2016).
3. Williamson, C. J.*, et al.* A large source of cloud condensation nuclei from new particle formation in the tropics. *Nature.* **574**, 399-403 (2019).
4. Tassel, C.*, et al.* Oxidative potential of atmospheric particles in Europe and exposure scenarios. *Nature.* **647**, 109-114 (2025).
5. Kulmala, M. How Particles Nucleate and Grow. *Science.* **302**, 1000-1001 (2003).
6. Almeida, J.*, et al.* Molecular understanding of sulphuric acid–amine particle nucleation in the atmosphere. *Nature.* **502**, 359-363 (2013).
7. Bianchi, F.*, et al.* New particle formation in the free troposphere: A question of chemistry and timing. *Science.* **352**, 1109-1112 (2016).
8. Wang, M.*, et al.* Synergistic HNO3–H2SO4–NH3 upper tropospheric particle formation. *Nature.* **605**, 483-489 (2022).
9. Shen, J.*, et al.* New particle formation from isoprene under upper-tropospheric conditions. *Nature.* **636**, 115-123 (2024).
10. He, X.-C.*, et al.* Role of iodine oxoacids in atmospheric aerosol nucleation. *Science.* **371**, 589-595 (2021).
11. Baalbaki, R.*, et al.* Role of methanesulfonic acid in atmospheric particle nucleation and growth. *Nature.* **655**, 1204-1211 (2026).
12. Zhao, B.*, et al.* Global variability in atmospheric new particle formation mechanisms. *Nature.* **631**, 98-105 (2024).

13. McGrath, M. J.*, et al.* Atmospheric Cluster Dynamics Code: a flexible method for solution of the birth-death equations. *Atmos Chem Phys.* **12**, 2345-2355 (2012).
14. Yu, F.*, et al.* H2SO4–H2O–NH3 ternary ion-mediated nucleation (TIMN): kinetic-based model and comparison with CLOUD measurements. *Atmos Chem Phys.* **18**, 17451-17474 (2018).
15. Bai, X., Lian, Y., Peng, J., Mao, H. & Jiang, S. Ethylenediamine-Enhanced Iodic Acid Nucleation: Mechanistic Insights into Marine New Particle Formation. *Environ Sci Technol.* **59**, 22772-22783 (2025).
16. Jiang, S.*, et al.* Enhancement of Formic Acid on New Particle Formation Involving Methanesulfonic Acid and Ethanolamine. *Journal of Geophysical Research: Atmospheres.* **131**, e2025JD044331 (2026).
17. Bai, X.*, et al.* A Missing Source of New Particles in the Cold Arctic Atmosphere: The Synergistic Nucleation of Halogen Oxyacids. *Environ Sci Technol.* **60**, 21145-21158 (2026).
18. Kubečka, J.*, et al.* Atmospheric Sulfuric Acid–Multi-Base New Particle Formation Revealed through Quantum Chemistry Enhanced by Machine Learning. *The Journal of Physical Chemistry A.* **127**, 2091-2103 (2023).
19. Jiang, S.*, et al.* Towards fully ab initio simulation of atmospheric aerosol nucleation. *Nat Commun.* **13**, 6067 (2022).
20. Jiang, S., Liu, Y.-R., Wang, C.-Y. & Huang, T. Benchmarking general neural network potential ANI-2x on aerosol nucleation molecular clusters. *Int J Quantum Chem.* **123**, e27087 (2023).
21. Elm, J. An Atmospheric Cluster Database Consisting of Sulfuric Acid, Bases, Organics, and Water. *ACS Omega.* **4**, 10965-10974 (2019).
22. Kubečka, J.*, et al.* Computational Tools for Handling Molecular Clusters: Configurational Sampling, Storage, Analysis, and Machine Learning. *ACS Omega.* **8**, 45115-45128 (2023).
23. Kubečka, J.*, et al.* Accurate modeling of the potential energy surface of atmospheric molecular clusters boosted by neural networks. *Env Sci Adv.* **3**, 1438-1451 (2024).
24. Seppäläinen, L., Kubečka, J., Elm, J. & Puolamäki, K. R. Fast and Interpretable Machine Learning Modeling of Atmospheric Molecular Clusters. *J Phys Chem A.* **130**, 902-913 (2026).
25. Kubečka, J.*, et al.* Current and future machine learning approaches for modeling atmospheric cluster formation. *Nature Computational Science.* **3**, 495-503 (2023).
26. Chen, T., Kornblith, S., Norouzi, M. & Hinton, G. A simple framework for contrastive learning of visual representations. In: *International conference on machine learning*). PmLR (2020).
27. Huang, J.*, et al.* Discovery of antimicrobial peptides targeting Acinetobacter baumannii via a pre-trained and fine-tuned few-shot learning-based pipeline.

*Nat Commun.* **17**, 2475 (2026).

28. Ahmad, W., Simon, E., Chithrananda, S., Grand, G. & Ramsundar, B. Chemberta-2: Towards chemical foundation models. *arXiv preprint arXiv:220901712.* (2022).

29. Zhang, D.*, et al.* DPA-2: a large atomic model as a multi-task learner. *npj Computational Materials.* **10**, 293 (2024).

30. Liu, X.*, et al.* Fine-Tuning Universal Machine-Learned Interatomic Potentials: A Tutorial on Methods and Applications. *arxiv.* **162**, (2025).

31. Brandon, M. W., Misko, D. & Xiang, F. UMA: A Family of Universal Models for Atoms. *arXiv.* **118**, 2599-2611 (2025).

32. Kabylda, A.*, et al.* Molecular Simulations with a Pretrained Neural Network and Universal Pairwise Force Fields. *Journal of the American Chemical Society.* **147**, 33723-33734 (2025).

33. Wu, Z.*, et al.* A Machine Learning Interatomic Potential Data Set and Model for Catalysis with Local Fine-Tuning to Chemical Accuracy. *JACS Au.* **5**, 6151-6161 (2025).

34. Foster, A.*, et al.* An ab initio foundation model of wavefunctions that accurately describes chemical bond breaking. *Nat Commun.* **17**, 9976 (2026).

35. Husistein, R. T. & Reiher, M. A New Paradigm for Computational Chemistry. *Journal of the American Chemical Society.* (2026).

36. Yao, L.*, et al.* Atmospheric new particle formation from sulfuric acid and amines in a Chinese megacity. *Science.* **361**, 278-281 (2018).

37. Cai, R.*, et al.* Sulfuric acid–amine nucleation in urban Beijing. *Atmos Chem Phys.* **21**, 2457-2468 (2021).

38. Cai, R.*, et al.* The missing base molecules in atmospheric acid–base nucleation. *National Science Review.* **9**, nwac137 (2022).

39. Wu, H., Knattrup, Y., Jensen, A. B. & Elm, J. Cluster-to-particle transition in atmospheric nanoclusters. *Aerosol Research.* **2**, 303-314 (2024).

40. Knattrup, Y., Kubečka, J., Ayoubi, D. & Elm, J. Clusterome: A Comprehensive Data Set of Atmospheric Molecular Clusters for Machine Learning Applications. *ACS Omega.* **8**, 25155-25164 (2023).

41. Engsvang, M., Kubečka, J. & Elm, J. Toward Modeling the Growth of Large Atmospheric Sulfuric Acid–Ammonia Clusters. *ACS Omega.* **8**, 34597-34609 (2023).

42. Elm, J. Clusteromics I: Principles, Protocols, and Applications to Sulfuric Acid–Base Cluster Formation. *ACS Omega.* **6**, 7804-7814 (2021).

43. Brandenburg, J. G., Bannwarth, C., Hansen, A. & Grimme, S. B97-3c: A revised low-cost variant of the B97-D density functional method. *J Chem Phys.* **148**, 064104 (2018).

44. Wu, H., Engsvang, M., Knattrup, Y., Kubečka, J. & Elm, J. Improved Configurational Sampling Protocol for Large Atmospheric Molecular Clusters. *ACS Omega.* **8**, 45065-45077 (2023).

45. Peng, A.*, et al.* LAMBench: a benchmark for large atomistic models. *npj Computational Materials.* **12**, 62 (2026).

46. Zhang, D.*, et al.* A graph neural network for the era of large atomistic models. *npj Computational Materials.* **12**, 276 (2026).

47. Li, T., Li, W., Zhang, L., Zhang, D. & Wang, H. DPA4: Pushing the Accuracy-Cost Frontier of Interatomic Potentials with EMFA SO(2) Convolution. *arXiv.* **2606.02419**, (2026).

48. Wang, H., Zhang, L., Han, J. & E, W. DeePMD-kit: A deep learning package for many-body potential energy representation and molecular dynamics. *Computer Physics Communications.* **228**, 178-184 (2018).

49. Zeng, J.*, et al.* DeePMD-kit v2: A software package for deep potential models. *The Journal of Chemical Physics.* **159**, 054801 (2023).

50. Zeng, J.*, et al.* DeePMD-kit v3: A Multiple-Backend Framework for Machine Learning Potentials. *Journal of Chemical Theory and Computation.* **21**, 4375-4385 (2025).

51. Zhang, J. & Dolg, M. ABCluster: the artificial bee colony algorithm for cluster global optimization. *Phys Chem Chem Phys.* **17**, 24173-24181 (2015).

52. Zhang, J. & Dolg, M. Global optimization of clusters of rigid molecules using the artificial bee colony algorithm. *Phys Chem Chem Phys.* **18**, 3003-3010 (2016).

53. Grimme, S., Bannwarth, C. & Shushkov, P. A Robust and Accurate Tight-Binding Quantum Chemical Method for Structures, Vibrational Frequencies, and Noncovalent Interactions of Large Molecular Systems Parametrized for All spd-Block Elements (Z = 1–86). *Journal of Chemical Theory and Computation.* **13**, 1989-2009 (2017).

54. Wu, H., Engsvang, M., Knattrup, Y., Kubečka, J. & Elm, J. Improved Configurational Sampling Protocol for Large Atmospheric Molecular Clusters. *ACS Omega.* **8**, 45065-45077 (2023).

55. Lu, T. Graphically Revealing Weak Interactions in Dynamic Environments Using amIGM Method. In: *Computational Methods for the Analysis of Non-Covalent Interactions* (eds Martín-Fernández C., Macgregor S. A.). Springer Nature Switzerland (2025).

56. Lu, T. Visualization Analysis of Covalent and Noncovalent Interactions in Real Space. *Angewandte Chemie International Edition.* **64**, e202504895 (2025).

57. Lu, T. & Chen, F. Multiwfn: A multifunctional wavefunction analyzer. *Journal of Computational Chemistry.* **33**, 580-592 (2012).

58. Lu, T. A comprehensive electron wavefunction analysis toolbox for chemists, Multiwfn. *The Journal of Chemical Physics.* **161**, (2024).

59. Neefjes, I., Kubečka, J. & Elm, J. Machine learning interatomic potentials with accurate long-range interactions for molecular dynamics collision simulations of atmospherically-relevant molecules. *Atmos Chem Phys.* **26**, 7631-7645 (2026).

60. Kähärä, J., *et al.* Enhanced configurational sampling methods reveal the importance of molecular stiffness for clustering of oxygenated organic molecules. *Phys Chem Chem Phys.* **27**, 23410-23420 (2025).